# Probability evolution of bistable states in a passive erbium-doped fiber ring cavity

HSUAN-SEN WANG,[1] HONG LIU,[2] DONGZHOU WANG,[3] GONG-RU LIN,[4,5] AND CHAO-KUEI LEE[1,*]

*[1]Department of Photonics, National Sun Yat-sen University, Kaohsiung 80424, Taiwan*
*[2]State Key Laboratory of Crystal Materials, Shandong University, Jinan 250100, China*
*[3]Jinan Institute of Quantum Technology and Jinan Branch of Hefei National Laboratory, Jinan 250101, China*
*[4]Graduate Institute of Photonics and Optoelectronics, National Taiwan University, Taipei 10617, Taiwan*
*[5]grlin@ntu.edu.tw*
**chuckcklee@yahoo.com*

**Abstract:** A passive erbium-doped fiber ring cavity can switch randomly between two output states. How their occupation probabilities evolve with incident power remains unclear. We measured successive outputs at fixed incident powers and estimated the probabilities from the low- and high-power sample counts. Within the 2.78–3.85 mW bistable region, the high-power fraction rose from 9.5% to 89.0% as the incident power increased from 3.14 mW to 3.60 mW. The relative effective free energy derived from the measured amplitude distributions showed that the deeper well shifted to the high-power state. The all-fiber cavity combines incident-power control with output-power readout for potential binary random sampling.

## Introduction

Optical bistability allows two stable outputs at the same input. It was first modeled for a driven Fabry–Perot cavity containing an intensity-dependent absorber [1]. Strong absorption limits field buildup in the low-intensity state. In the high-intensity state, saturation reduces the absorption loss, and the stronger intracavity field sustains saturation. The states switch at different inputs on up and down sweeps, giving rise to hysteresis. A simplified model of two-level atoms driven by an external coherent field couples the intracavity field, the medium polarization, and the population difference, and gives analytical expressions for the atomic density required for bistability and the incident field amplitude at which the output jumps [2]. Starting from the Maxwell–Bloch equations with field propagation and cavity-mirror boundary conditions, this mean-field model corresponds to the spatial average of the intracavity field, with an effective cavity loss describing light leaving through the mirrors [3].

The stationary distribution of an absorptive bistable system changes from one peak to two as the incident field varies. The peak positions, widths, and weights determine the average field amplitude, which remains a continuous, single-valued function of the input [4]. When the stochastic field amplitude is described with a Fokker–Planck equation, the stationary amplitude density decreases exponentially with the generalized free energy [5]. Higher density therefore corresponds to lower free energy, and the two peaks locate the minima of a double well. For weak perturbations, the minima approximately coincide with the stable semiclassical solutions, and the intervening maximum corresponds to the unstable solution. The negative logarithm of the stationary amplitude density gives a relative effective free energy. The peak-density ratio sets the difference between the minima, and each peak area gives the probability weight of its state. Two-state statistics at fixed drive have been measured in a rubidium ring cavity, where stronger applied noise increased the high-power-state probability [6]; in a cavity containing a single cesium atom, where the bimodal distribution was consistent with finite-lived metastable states [7]; and in a semiconductor micropillar, where the dominant state shifted from low to high photon density as the incident power setting crossed the center of the bistable region [8]. In coherently driven nonlinear cavities, a scalar potential gives an effective equilibrium description of the intracavity light in limited regimes of bistability [9], and the stochastic switching between the two states shows thermodynamic irreversibility [10].

Photonic hardware has also been used to sample probability distributions. Photonic recurrent Ising samplers draw samples from the Gibbs distribution of an Ising problem and use noise as a resource to speed up the ground-state search [11,12]. C. Roques-Carmes et al. then injected vacuum-level bias pulses into a degenerate optical parametric oscillator (OPO) and controlled the probabilities of its two output states, phase states separated by $\pi$ that are distinguished by interferometric readout and pictured as the two wells of a double-well potential [13]. Such controllable probabilities define a probabilistic bit (p-bit), a two-state unit whose probabilities are set by an external input, and magnetic tunnel junctions have been used as p-bits for integer factorization [14]. Biased OPOs coupled to electronic feedback have been used for handwritten-digit recognition and generation [15], and numerical simulations show that coupled biased OPOs can emulate stochastic logic [16]. Optoelectronic heterojunctions also support sub-millivolt probability control [17], and chaotic light from erbium-doped fiber can supply continuous entropy [18]. In the absorptive cavity studied here, incident power shifts the state probabilities [4], and output power identifies the state.

Bistability has been reported in a $CO_2$ laser containing a $CH_3I$ saturable absorber, where it occurred together with passive Q-switching [19]; in a diode-pumped $Nd:Lu_{0.8}Gd_{0.2}VO_4$ microchip laser containing an intracavity Cr:YAG saturable absorber [20]; and in an erbium-doped fiber ring laser, where comparing the saturable absorption of the fiber with the bistability parameters gave the length of gain fiber acting as a saturable absorber [21]. In a passive erbium-doped fiber (EDF) ring cavity, the unpumped EDF provides saturable absorption and the fiber coupler provides feedback. L. Luo and P. L. Chu related bistability to the fiber absorption, coupling ratio, and coupler loss in a single-coupler model [22]. L. G. Luo et al. drove a ring containing 1.3 m of EDF with a 1 mW single-longitudinal-mode distributed-feedback laser, observed nearly purely absorptive bistability with a 2 ms response, and found that the measured hysteresis agreed with the steady-state model [23]. However, a single output value on a sweep does not fully describe the distribution or the occupation probabilities of the two states at fixed incident power. Perturbations can drive the output between two locally stable branches, and the preparation conditions affect measurements over a finite observation time [4,5]. It therefore remains to be investigated how the occupation probabilities of the low- and high-power states, measured at fixed incident power, evolve as that power is varied in externally driven passive fiber cavities based on saturable absorption.

In this work, we drove a passive EDF ring cavity with an external light source and recorded output time series at a series of fixed incident powers. The fraction of samples in each output group traces the probability evolution of the two bistable states as the dominant state changes from the low-power to the high-power state. From the field-amplitude distribution, we constructed a relative effective free energy to show how the relative depths of the two wells evolve with incident power. Because the incident power sets the probability of reading the high-power state, the measured probability evolution points to the possibility of using the passive EDF ring cavity as a p-bit with an all-fiber configuration and a power-level readout.

## Experimental setup

We used a homemade continuous-wave erbium-doped fiber laser as the external light source to drive the passive EDF ring cavity shown in Fig. 1. Light enters through a 95:5 input coupler and passes successively through 4 m of unpumped EDF with a specified peak absorption of 15 dB/m, a tunable bandpass filter (TBF) selecting the 1560 nm band, and a 95:5 output coupler. Of this light, 95% returns to the input coupler through an optical isolator (ISO), which makes the ring unidirectional, and 5% goes to an optical spectrum analyzer (OSA). We set the incident power through the pump current of the external source and converted each current to incident power with a pre-measured calibration curve. The up sweep covered 91 settings from 400 mA to 850 mA in 5 mA steps. At each setting, 200 spectra were recorded back-to-back.

At each incident power setting, we sorted the 200 spectral peak powers in ascending order and determined the largest gap between adjacent values. If the gap was at least 0.02 μW, we assigned the samples below the gap to the low-power state and those above it to the high-power state. A single cluster at the start of the up sweep was assigned to the low-power state. At subsequent settings, a single cluster retained the state of the last sample at the preceding setting. If that state was the low-power state and the median power of the new cluster was at least twice the median power of that state at the preceding setting, we assigned the new cluster to the high-power state. After classifying all samples at each setting, we estimated the occupation probability of the high-power state by dividing the number of high-power-state samples by the total number of samples at that setting (200).

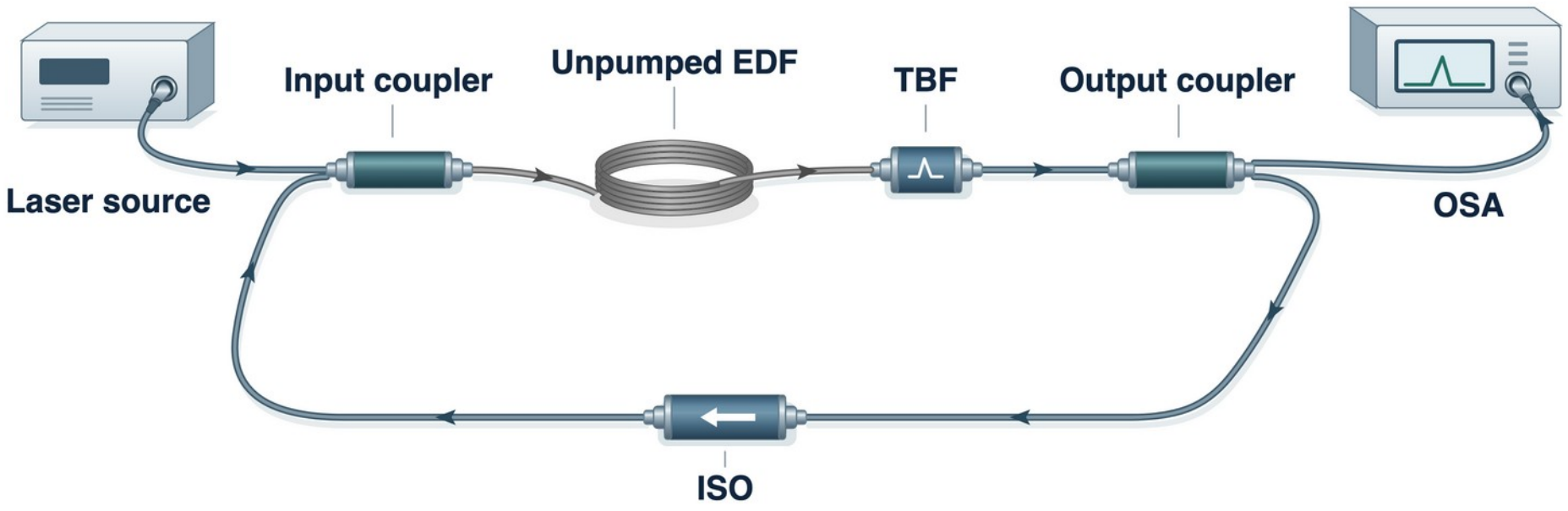

Fig. 1. Experimental setup of the passive EDF ring cavity. TBF, tunable bandpass filter; ISO, optical isolator; OSA, optical spectrum analyzer.

## Results and discussion

At a fixed incident power setting, the peak power of the cavity output varied from spectrum to spectrum. To follow this variation, we arranged the readings in acquisition order, taking the peak power in the 1550–1570 nm band of each spectrum as one sample. Ten representative settings were selected every 50 mA along the 400–850 mA up sweep. At 650 mA (3.47 mW), for example, the samples in Fig. 2(a) cluster into a low-power range with a median of 0.048 μW and a high-power range with a median of 0.186 μW. Readings taken at different times fall into these two ranges, which we designate as the low-power state and the high-power state according to their output powers. The power fluctuates within each state, and the spread is wider in the high-power state. The 200 output samples recorded at this setting give the power distribution in Fig. 2(b). Its two peaks correspond to the two power ranges in which successive samples cluster, with fewer samples at intermediate powers. Of these 200 samples, 85 belong to the low-power state and 115 to the high-power state. The high-power state accounts for 57.5% of the samples. In Fig. 2(b), the bars show the histogram and the curve gives the unit-area Gaussian kernel density estimate, $\hat{p}(P_{\mathrm{out}})$, with a bandwidth of 1.5% of the output power. Both are divided by the largest density among the ten settings, $\hat{p}_{\mathrm{max}}$. The samples preserve their time order, while the bimodal distribution shows the positions, widths, and weights of the peaks [4].

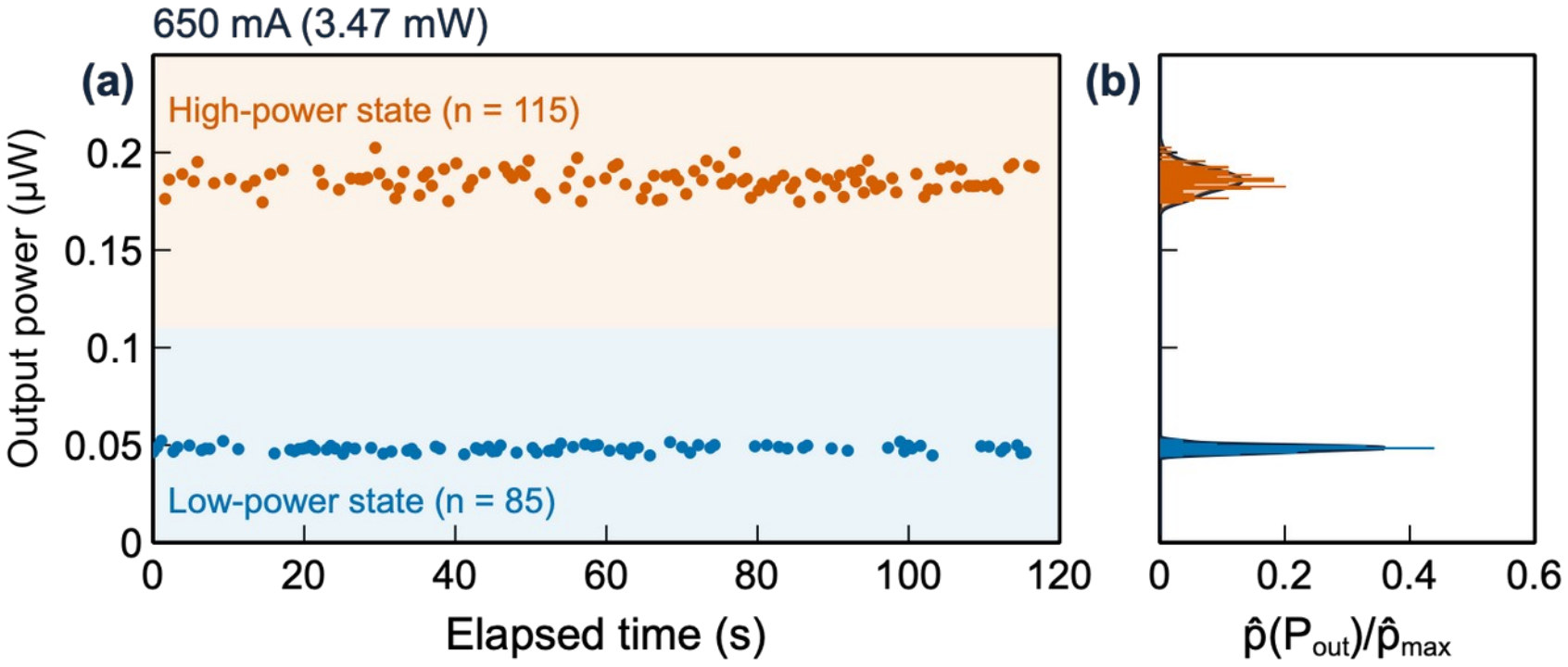

Fig. 2. Successive output-power samples and their distribution at 650 mA (3.47 mW). (a) Successive samples. (b) Power distribution of the same 200 samples: histogram (bars) and Gaussian kernel density estimate (curve).

To determine the bistable region, we measured the switching thresholds in separate up and down sweeps of the same configuration in 10 mA steps. The output switched from the low-power state to the high-power state at a turn-on threshold of 800 mA (3.85 mW) on the up sweep and back to the low-power state at a turn-off threshold of 460 mA (2.78 mW) on the down sweep. The bistable region therefore spans 2.78–3.85 mW. The 10 mA step limits the threshold resolution to about 0.04 mW near the turn-off threshold. At the lowest setting, 400 mA (2.50 mW), samples cluster mainly in the low-power range, with a median power of 0.023 μW and one dominant distribution peak. The record at 450 mA (2.74 mW), one step below the turn-off threshold, contains one higher reading of 0.116 μW, with the remaining samples concentrated at lower powers. At 500 mA (2.95 mW), no samples fall in the high-power range. Low-power samples dominate all three distributions. As the incident power increases, the fraction of samples in the high-power state rises. The high-power state accounts for 9.5% at 550 mA (3.14 mW). Its fraction rises to 29.0% at 600 mA (3.31 mW), 57.5% at 650 mA (3.47 mW), and 89.0% at 700 mA (3.60 mW). The two groups remain separated in power, and each shifts to higher power as the incident power increases. At still higher incident powers, nearly all samples fall in the high-power range. Two low-power samples remain at 750 mA (3.73 mW) and one at 800 mA (3.85 mW). At 850 mA (3.95 mW), all 200 samples lie in the high-power state.

Fig. 3 shows the output-power distributions at all 91 up-sweep settings. The color scale is $\hat{p}(P_{\text{out}})/\hat{p}_{\text{max}}$, with $\hat{p}_{\text{max}}$ taken over all settings. Each column uses the same kernel estimator and all 200 samples at that setting. For display, we interpolated linearly along the incident-power axis and smoothed with a Gaussian of 0.35 times the setting interval. Both output bands shift upward with incident power, and both contain samples at intermediate incident powers. The high-power band is broader.

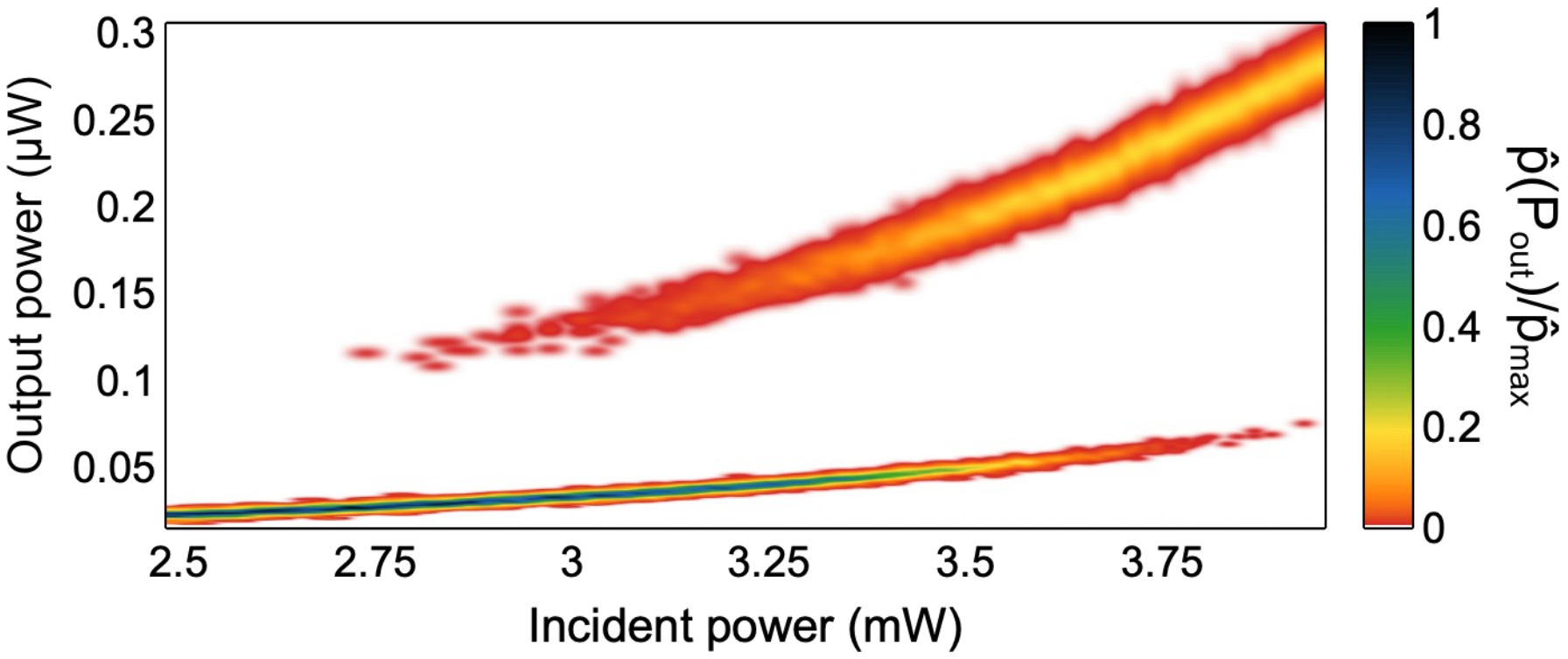

Fig. 3. Output-power probability distributions over the full incident-power range of the up sweep. The color scale gives the relative probability density at each incident power, ranging from 0 to 1.

The fractions of samples in each state indicate only how often each state appears. To compare the relative stability of the two states, we further converted the measured distributions to a relative effective free energy. At 650 mA (3.47 mW), the two distribution peaks are clearly resolved and both states contain multiple samples, so their peak positions and relative densities can be compared. To compare with statistical theories of absorptive bistability expressed in terms of field amplitude [4,5], we converted these output powers to normalized field amplitudes,

$$X = \sqrt{\frac{P_{\text{out}}}{T_{\text{out}} P_{\text{sat}}}}, \tag{1}$$

where $P_{\text{out}}$ is the measured output power, $T_{\text{out}} = 0.05$ is the output coupling fraction, and $P_{\text{sat}} \simeq 0.493$ mW is the saturation power. Because power is proportional to the square of the field amplitude, we re-estimated the amplitude distribution from the converted samples. Fig. 4(a) shows this distribution. The low-amplitude density peak lies at $X_{\text{L}} \simeq 0.0443$ and the high-amplitude peak at $X_{\text{H}} \simeq 0.0868$. These peaks correspond to the two output groups sampled successively at this setting. Taking the negative logarithm of the measured amplitude density maps its two peaks to two well minima. The ratio of the peak densities sets the difference between the minima. We define the relative effective free energy as

$$\Phi(X) = -\ln\left[\frac{\hat{p}_X(X)}{p_{\text{ref}}}\right] + K, \tag{2}$$

where $\hat{p}_X(X)$ is the Gaussian kernel estimate of the amplitude density with a bandwidth of 0.000535. In Fig. 4(a), the estimate is divided by the largest amplitude density among the ten settings, $\hat{p}_{\text{max}}$. The reference density is $p_{\text{ref}}$, and $K$ sets the zero of $\Phi$ at the mean of the two minimum levels for a double well and at the dominant minimum for a single well. The representative amplitudes and the relative levels of the two minima within each setting can therefore be compared. In Fig. 4(b), blue marks the low-power state and orange the high-power state. The points give the negative logarithms of the nonempty histogram-bin densities with the same zero. The dark dashed guide curve follows the measured positions and relative levels of the two well minima. Within the power ranges occupied by the two sample groups, the measured amplitude density determines the positions and relative levels of the two well minima. Estimating the central barrier height from the density would require adequate sampling between the groups [24]. The guide curve in Fig. 4(b) therefore shows the barrier and the outer extensions only schematically. Even so, this representation captures how the relative effective free energy changes as the incident power increases.

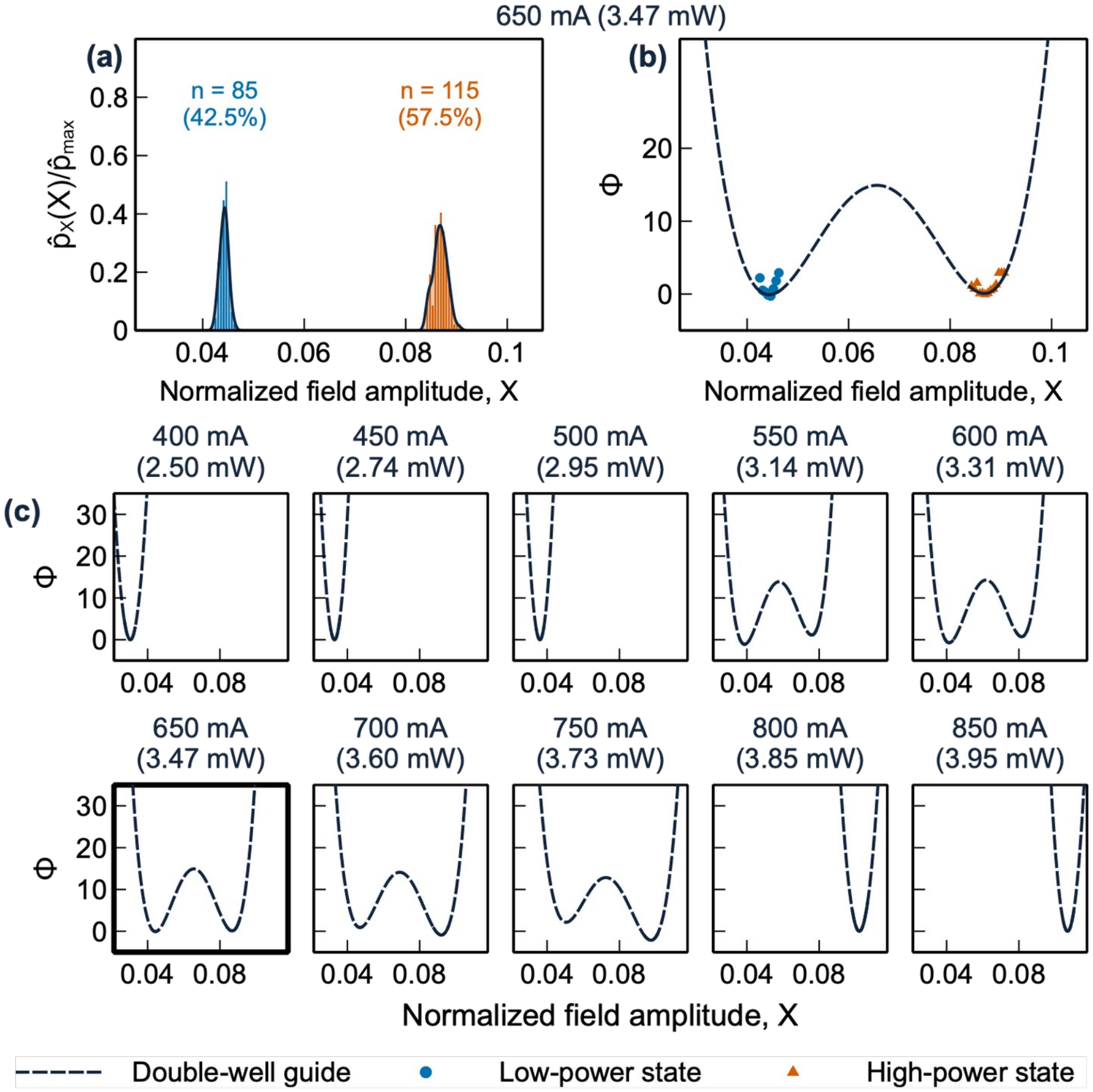

Fig. 4. Amplitude distribution and relative effective free energy. (a) Amplitude distribution at 650 mA (3.47 mW): histograms (bars) and Gaussian kernel density estimates (curves). (b) Relative effective free energy obtained from the same distribution. (c) Guide curves at different incident powers. Each panel gives the pump current of the external light source and the corresponding incident power, and the bold frame marks the setting shown in (a) and (b).

The difference between the well minima gives the relative free-energy levels of the states:

$$\Delta\Phi = \Phi(X_{\mathrm{H}}) - \Phi(X_{\mathrm{L}}) = -\ln\left[\frac{\hat{p}_X(X_{\mathrm{H}})}{\hat{p}_X(X_{\mathrm{L}})}\right]. \tag{3}$$

At this setting, $\Delta\Phi \simeq 0.15$, and the two wells are nearly equal in depth. Fig. 4(c) shows the relative effective free energy at the ten settings. The low-power state dominates at the three lowest settings, and its minimum moves to larger amplitudes as the incident power increases. At 550 mA (3.14 mW), both states are sampled, the low-power minimum is lower, and the difference between the minima is 2.22. The difference falls to 0.15 at 650 mA (3.47 mW). At 700 mA (3.60 mW), the difference is −1.80, and the high-power minimum is lower. The high-amplitude well dominates at the three highest settings. Although at 650 mA the low-power state accounts for only 42.5% of the samples, its narrower distribution produces a density peak of similar height to that of the broader high-power distribution. In the mean-field model, a small perturbation displaces the field amplitude from a stable branch, and the displacement then decays. The decay rate on the upper branch is smaller than that on the lower branch [25]. R. Bonifacio et al. used the same model to obtain a stationary distribution whose lower-branch peak is narrower than its upper-branch peak [4]. The observed width difference is consistent with this trend. The fractions of samples compare the total weights over ranges of amplitude, whereas the difference between the well minima compares the densities at the two peaks. R. Bonifacio et al. calculated the average field of a bimodal distribution from the peak widths and relative weights, likewise showing that equal peak heights and equal state probabilities are distinct conditions.

To represent the two-state statistics in binary form, we label the low-power state 0 and the high-power state 1 and denote by $P(1)$ the high-power fraction of the 200 samples at each setting. Fig. 5(a) shows that this fraction generally rises over the up sweep. The well positions are taken from Fig. 4(c), the circle areas give the state fractions, and the barriers are schematic. Both 0 and 1 appear in all three time records in Fig. 5(b). By sampling the output at fixed incident powers, we resolved distinct two-state distributions in the passive EDF ring cavity, whereas earlier measurements on this type of cavity recorded the input–output hysteresis by scanning the incident power with a triangular waveform [23]. As the incident power increases, the distribution shifts from predominantly low-power to predominantly high-power output. This tunable two-state probability is the property that a p-bit requires, which suggests the cavity as a candidate element for binary random sampling. P-bits have been used for optimization, image recognition, and image generation. Fig. 5(c) sketches how the cavity might be used in such tasks, with a processor that reads the bits and resets the incident power. On the left, coupled bits are updated through feedback for optimization [17,26], and probabilities such as those in Fig. 5(a) are what simulations of integer factorization and Max-Cut require [17]. On the right, the bits would sample hidden nodes for recognition or pixel values for generation [15]. Unlike biased OPOs, which use phase readout and synchronized bias pulses [13,15], the fiber cavity is driven by a continuous-wave laser, its probability is tuned by a single parameter, the incident power, and its state is read from the output power.

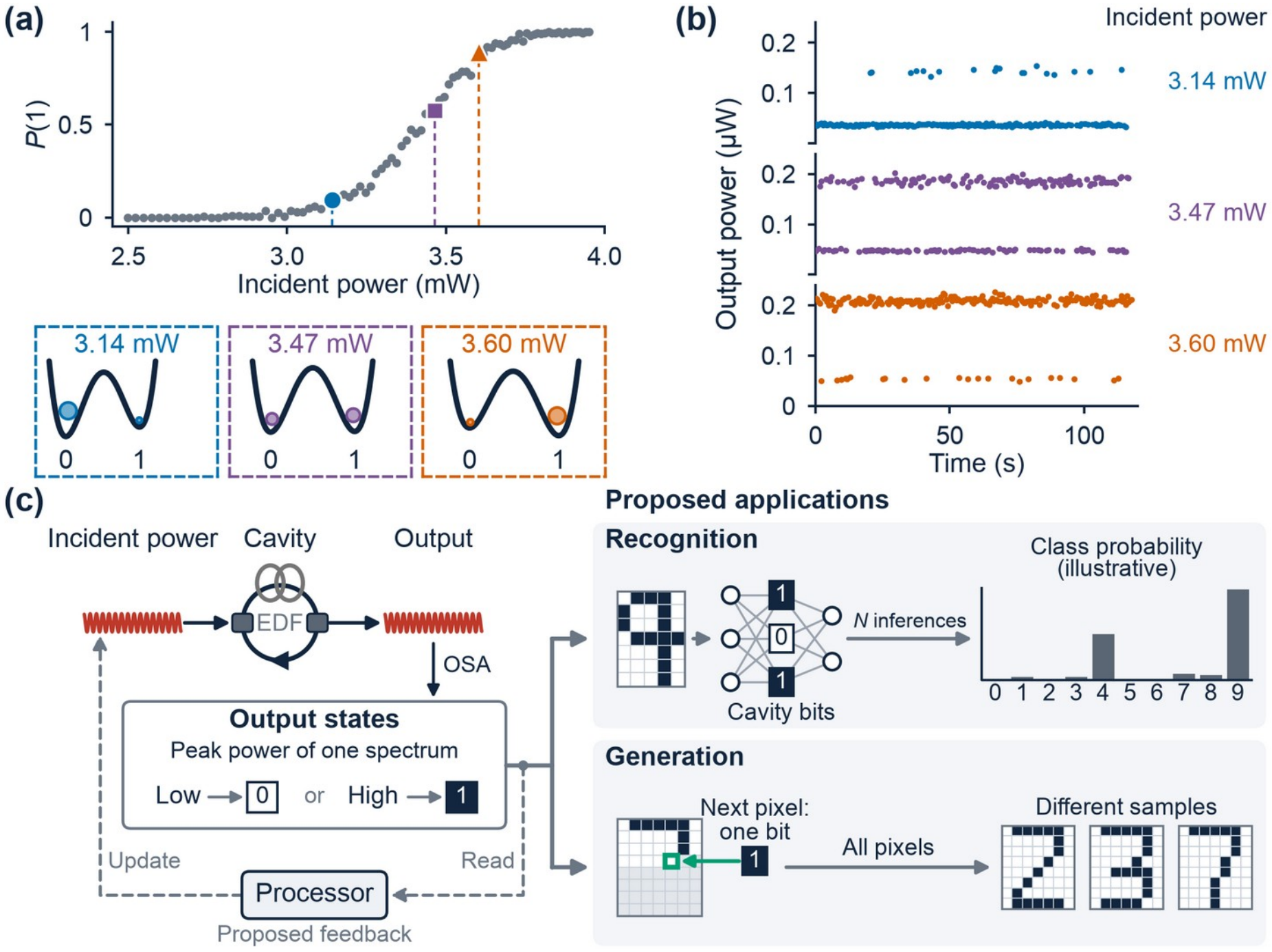

Fig. 5. P-bit readout from the fiber cavity and potential applications. (a) Fraction of samples in the high-power state, $P(1)$, versus incident power. Colored points and dashed lines mark the three incident powers in (b), and the insets below show the corresponding double wells, where the area of each circle is proportional to the fraction of samples in that state. (b) Output-power time series at 3.14, 3.47, and 3.60 mW. (c) Schematic of the envisioned use of bits read from the peak power of each spectrum for handwritten-digit recognition and generation [15].

## Conclusion

We sampled the output of a passive erbium-doped fiber ring cavity repeatedly at fixed incident powers and obtained the occupation probabilities of its two output states from the measured distributions. Within the bistable region, increasing the incident power shifted the probability from the low-power state to the high-power state, and the dominant state changed accordingly. The relative effective free energy obtained from the same distributions showed the corresponding reversal of the two wells, with the deeper well moving from the low-power state to the high-power state. The two quantities describe different properties: the peak areas give how often each state occurs, whereas the peak-density ratio sets the relative depths of the wells, so nearly equal well depths can coexist with unequal probabilities. In this all-fiber cavity, the incident power sets the probability of the high-power state and the output power identifies the state, the combination that a probabilistic bit requires.

**Funding.** National Science and Technology Council (115-2112-M-110-008, 115-2119-M-001-009, 113-2221-E-002-101-MY3, 115-2119-M-002-003).

**Acknowledgment.** The authors thank Profs. Wen-Hsuan Kuan and Kuei-Huei Lin (Department of Applied Physics and Chemistry, University of Taipei) for helpful discussions. We also thank I-Hsuan Chen (Department of Photonics, National Sun Yat-sen University) for assistance with the measurements. The schematic of the experimental setup in Fig. 1 was drawn with code generated by Codex (OpenAI, model GPT-6.2 astra). No experimental data were generated or altered using AI tools.

**Disclosures.** The authors declare no conflicts of interest.

**Data availability.** Data underlying the results presented in this paper are not publicly available at this time but may be obtained from the authors upon reasonable request.